\documentclass[11pt, colorlinks=true, linkcolor=blue, citecolor=blue, urlcolor=blue, pdfusetitle]{article}
\usepackage[T1]{fontenc}
\usepackage{lmodern}
\usepackage{microtype}

\usepackage[margin=1in]{geometry}
\usepackage{amsmath,amssymb,amsthm}
\usepackage{mathtools}
\usepackage{hyperref}
\usepackage{enumitem}
\usepackage[title,titletoc]{appendix}
\usepackage{authblk}

\hypersetup{pdfauthor={Simon Chen and Xuzhu (Ruth) Wang}}

\newtheorem{theorem}{Theorem}[section]
\newtheorem{lemma}[theorem]{Lemma}
\newtheorem{proposition}[theorem]{Proposition}
\newtheorem{corollary}[theorem]{Corollary}
\theoremstyle{definition}

\DeclareMathOperator{\dist}{dist}
\newcommand{\Hilb}{\mathcal{H}}
\newcommand{\R}{\mathbb{R}}
\newcommand{\N}{\mathbb{N}}

\title{Can one hear the shape of a drum? Yes, if struck hard enough}
\author[1,2,*]{Simon Chen}
\author[1,2]{Xuzhu (Ruth) Wang}
\affil[1]{Department of Physics and Astronomy, University of Waterloo, Waterloo, Ontario, Canada}
\affil[2]{Perimeter Institute for Theoretical Physics, Waterloo, Ontario, Canada}
\affil[*]{Corresponding author: \href{mailto:simon.chen@uwaterloo.ca}{\nolinkurl{simon.chen@uwaterloo.ca}}}
\date{\vspace{-2em}}

\begin{document}
\maketitle

\begin{abstract}
Can one hear the shape of a drum? When a drum is tapped lightly, it vibrates at resonant frequencies determined by its Dirichlet spectrum. It is well known that this spectrum does not, in general, determine the drum's shape. However, when the drum is struck harder, one also begins to hear the nonlinear interactions between its normal modes. Kempf showed that such mode couplings contain geometric information beyond what is provided by the spectrum and that it is possible to recover the metric of a curved spacetime manifold from the spectrum of a self-adjoint operator together with the coefficients of a local interaction vertex. We ask whether the same data also suffice to recover the boundary of a Euclidean domain. The answer is yes. For any $\phi^n$ interaction with integer $n \geq 3$, we give an explicit procedure that reconstructs the domain and its boundary up to rigid transformation. The procedure applies to all bounded Euclidean domains satisfying a sharp regularity condition.
\end{abstract}



\section{Introduction}
\label{sec:intro}

In 1911, Weyl established one of the earliest results in spectral geometry by showing that the area of a planar domain is determined by the asymptotic distribution of its Dirichlet eigenvalues \cite{We}. This raised the question of how much more geometric information is contained in the full Dirichlet spectrum. In particular, Kac asked whether the spectrum determines a planar domain up to rigid transformation \cite{Kac}. Using an extension of Sunada's method \cite{Su}, Gordon, Webb, and Wolpert answered this question in the negative by constructing noncongruent polygonal domains with identical Dirichlet spectra \cite{GWW1,GWW2}.

The Dirichlet spectrum, however, describes the drum only in the linear regime. In this regime, the normal modes oscillate independently, and one hears only the drum's resonant frequencies. Striking the drum harder generates nonlinear interactions between the modes. These mode couplings are also audible, and they contain information beyond the spectrum. Listening to them could therefore tell us more about the geometry of the drum. We describe this nonlinear regime using a local \(\phi^n\) interaction with coupling constant \(\lambda > 0\) and integer \(n \geq 3\). The coupling strengths between the normal modes then correspond to the coefficients of the interaction vertex, written in the eigenbasis of the Laplacian formed by these modes. 

Like the Dirichlet eigenvalues, these vertex coefficients are geometric invariants, in the sense that they do not depend on coordinates and are unchanged under rigid transformations of the domain. The idea of using this set of geometric invariants originates from Kempf, who showed that it is possible to recover the metric of a curved spacetime manifold from the spectrum of a self-adjoint operator together with the matrix elements of a local interaction vertex expressed in the operator's eigenbasis \cite{Kempf18, Kempf21, Kempf25}. In this paper, we show that the same data also suffice to recover the boundary of a Euclidean domain.

From the Dirichlet eigenvalues and the \(n\)-vertex interaction coefficients written in an eigenbasis of the Laplacian, Theorem~\ref{thm:recon} gives an explicit procedure that reconstructs the domain and its boundary up to rigid transformation. Thus, one can hear the shape of a drum if one also listens to how its modes interact. The procedure applies to every bounded Euclidean domain that is regular in capacity. This regularity condition includes domains with smooth or Lipschitz boundaries and is less restrictive than even Wiener regularity.

For such domains, the spectrum and the vertex coefficients form a complete set of geometric invariants. Theorem~\ref{thm:rigidity} gives the corresponding uniqueness statement: two such drums have the same eigenvalues and vertex coefficients if and only if they are congruent and have the same coupling constant. Moreover, we show that the regularity assumption is sharp (Corollary~\ref{cor:capacity}), and that, for an arbitrary bounded domain, the procedure recovers its capacity-regular hull (Corollary~\ref{cor:hull}).

The idea behind the reconstruction comes from the observation that interactions in nature are local: a local interaction vertex is supported only where all its position arguments coincide. In this sense, it is the continuum analogue of an orthogonally decomposable tensor \cite{Ro}, which has a diagonal form in a suitable orthonormal basis. In our setting, the vertex is only known through its coefficients in an eigenbasis of the Laplacian. In this basis, the vertex has nonzero off-diagonal entries, since it records how the modes couple to one another. However, because the interaction is local, there must exist a change of basis under which these off-diagonal entries vanish, leaving the vertex supported only on its diagonal. This new generalized basis gives a position representation.

Finding such a basis amounts to diagonalizing the vertex, which is hard for tensors in general. However, assuming that an orthogonal decomposition exists, Kolda showed that tensor diagonalization reduces to a matrix eigenvalue problem \cite{Ko}. Following Kolda, we fix all but two indices of the vertex. Each resulting matrix represents multiplication by a product of $n-2$ modes in the eigenbasis, so these contracted vertex operators commute. Every vertex coefficient appears as an entry of one of these matrices, so simultaneously diagonalizing these matrices also diagonalizes the vertex. Since position states are not square-integrable, these operators have only approximate joint eigenvectors. Their approximate joint eigenvalues serve as abstract labels for the points of the drum but do not yet determine the distances between these points or their placement in Euclidean space.

To arrange the points, we let heat flow. From the labels and the eigenvalues, we build the Dirichlet heat kernel. At short times, its Gaussian decay gives the Euclidean distance between nearby points. For the distance to the boundary, we use the fact that the Dirichlet heat kernel is smaller than the free one at the point where heat is released. This is because, in the drum, heat that reaches the boundary is absorbed and never returns. In free space, this missing heat would return, but only after a round trip of at least twice the distance to the boundary. We thus obtain the distance to the boundary from the short-time exponential decay rate of the difference between the two heat kernels. Finally, we use these distances to glue the points together into a congruent copy of the original domain and its boundary.

To place our results in context, we discuss several existing rigidity theorems in inverse spectral geometry. For any two closed oriented Riemannian manifolds, Connes observed that they are isometric if and only if there exists a unitary map between their $L^2$ spaces that intertwines the Laplacians and conjugates the algebra of bounded multiplication operators on one space to that on the other \cite[Rem.~4.3]{Co}. On closed manifolds, Connes's theorem applies directly to the case \(n = 3\). The \(3\)-vertex coefficients are, up to the coupling constant, the matrix elements of multiplication by a single eigenfunction. Since multiplication by the eigenfunctions generates the algebra in Connes's theorem, it follows immediately that the spectrum and the \(3\)-vertex coefficients determine the manifold up to isometry. For bounded Euclidean domains regular in capacity, Arendt showed that two domains are congruent if and only if their Dirichlet heat semigroups are intertwined by an order isomorphism \cite[Thm.~1.2]{Ar}. Arendt, Biegert, and ter Elst extended this result to Riemannian manifolds \cite[Thm.~1.1]{ABtE}, while Arendt and Kennedy weakened the requirement of an order isomorphism to that of a disjointness-preserving operator \cite[Cor.~6.5]{AK}.

Rigidity theorems are uniqueness results. They give conditions under which two drums are congruent but do not show how to recover a drum from its invariants. Our reconstruction procedure differs in that it requires no prior knowledge of the domain, its function spaces, or its eigenfunctions. It is constructive since it computes the drum from the spectrum and vertex coefficients alone. More broadly, our results show that the geometry of a domain, including its boundary, is fully encoded in these geometric invariants.

\section{Setting}
\label{sec:setting}

Fix some integer \(d \geq 1\), and let $\Omega\subset\R^d$ be a bounded, connected, open set with boundary $\Gamma$. Unless otherwise stated, we assume throughout that $\Omega$ is regular in capacity, that is,
\begin{equation}
    \operatorname{cap}(B(x,r) \setminus \Omega) > 0 \quad \text{for all } x \in \Gamma, \ r > 0,
\end{equation}
where the capacity of a set \(A \subset \R^d\) is given by
\begin{equation}
    \operatorname{cap}(A) = \inf\left\{\|f\|^2_{H^1(\R^d)} : f \in H^1(\R^d), \, f \geq 1 \text{ a.e. on some open set } O \supseteq A\right\}.
\end{equation}

This class includes every domain whose boundary is locally the graph of a continuous function. In particular, it includes polygons, polyhedra, and domains with Lipschitz, $C^k$, $C^\infty$, or $C^\omega$ boundaries. For \(d=1\), it includes all bounded open intervals, since points have positive capacity. For \(d=2\), it includes every Jordan domain, even those with fractal boundaries, and every finitely connected domain whose complementary components are not single points. This class also contains domains that are not Wiener regular. Examples are, in $d\geq 3$, the Lebesgue spine and, in $d=2$, a disk from which a point $z$ and a sequence of closed disjoint disks accumulating at $z$ are removed, with their radii shrinking fast enough. Hence, regularity in capacity is less restrictive than classical Wiener regularity. However, this class excludes domains with boundary points at which the complement has zero capacity in some neighbourhood, such as a ball with one point removed in \(d \geq 2\).

Throughout, let \(\Hilb = L^2(\Omega)\) denote the real Hilbert space of square-integrable functions on \(\Omega\), and let \(-\Delta\) denote the Dirichlet Laplacian on \(\Omega\). Since \(\Omega\) is bounded, \(-\Delta\) has a discrete spectrum. We list its eigenvalues, counted with multiplicity, as \(0 < \omega_1 \leq \omega_2 \leq \cdots\) and choose an orthonormal basis \(\{u_k\}\) of \(\Hilb\), with \(-\Delta u_k = \omega_k u_k\). These eigenfunctions \(u_k\) are the normal modes of the drum, with corresponding frequencies \(\sqrt{\omega_k}\).

A vibration of the drum is a superposition \(\phi = \sum_k c_k u_k\) of normal modes, where \(c_k \in \R\) denotes the amplitude of the \(k\)-th mode. The energy of \(\phi\) has the quadratic component
\begin{equation}
    \frac{1}{2} \int_\Omega |\nabla\phi(x)|^2 \, dx = \frac{1}{2} \sum_k \omega_k c_k^2.
\end{equation}
On its own, this component describes the linear regime, in which the normal modes oscillate independently, since it is a sum of the energies of the individual modes. To introduce nonlinear coupling between the modes, we add the standard polynomial self-interaction of a real scalar field,
\begin{equation}
    \frac{\lambda}{n!}\int_\Omega \phi(x)^n \, dx,
\end{equation}
where \(n\geq3\) is an integer and \(\lambda>0\) is the coupling constant. This interaction is equivalently described by its \textbf{vertex} \(\Lambda\), the symmetric \(n\)-linear functional
\begin{equation}
    \Lambda(f_1,\ldots,f_n) \coloneqq \lambda \int_\Omega f_1(x) \cdots f_n(x) \, dx.
\end{equation}
The values of \(\Lambda\) on the eigenfunctions, $\Lambda_{i_1 \cdots i_n} \coloneqq \Lambda(u_{i_1}, \ldots, u_{i_n})$, are the \textbf{\(n\)-vertex coefficients}, which measure the interaction strength between the normal modes \(i_1,\ldots,i_n\). The functional \(\Lambda\) is defined on a suitable dense subspace of \(\Hilb\), such as \(X(\Omega) \coloneqq D\bigl((-\Delta)^{s/2}\bigr)\), with \(s \coloneqq \max\{1,d(1/2 - 1/n)\}\). Since \(X(\Omega)\hookrightarrow L^n(\Omega)\) \cite[Thm.~1.4(iv)]{FI}, H\"older's inequality gives \(|\Lambda(f_1, \ldots, f_n)| \leq \lambda \, \|f_1\|_{L^n} \cdots \|f_n\|_{L^n}\), so \(\Lambda\) is a bounded \(n\)-linear functional on \(X(\Omega)\). As the eigenfunctions span a dense subspace of \(X(\Omega)\), the coefficients $\Lambda_{i_1 \cdots i_n}$ are finite and determine \(\Lambda\). In terms of the mode amplitudes, the interaction energy of a vibration \(\phi \in X(\Omega)\) is
\begin{equation}
    \frac{1}{n!} \Lambda(\phi, \ldots, \phi) = \frac{1}{n!} \sum_{i_1, \ldots, i_n} c_{i_1} \cdots c_{i_n} \Lambda_{i_1 \cdots i_n},
\end{equation}
where the sum over \(i_1, \ldots, i_n\) is understood as the limit of its converging partial sums over \(i_1, \ldots, i_n \leq L\) as \(L \to \infty\).

The eigenbasis \(\{u_k\}\) is unique only up to orthogonal transformations within each eigenspace. Since the coefficients \(\Lambda_{i_1 \cdots i_n}\) are defined using the eigenfunctions, they depend on the choice of eigenbasis. Accordingly, we say that two drums $(\Omega, \lambda)$ and $(\Omega', \lambda')$ are \textbf{spectral--vertex equivalent} if there exist real orthonormal eigenbases of \(L^2(\Omega)\) and \(L^2(\Omega')\) in which \(\omega_k = \omega'_k\) and \(\Lambda_{i_1 \cdots i_n} = \Lambda'_{i_1 \cdots i_n}\) for all indices. Equivalently, two drums are spectral--vertex equivalent if and only if there exists a unitary \(U \colon L^2(\Omega)\to L^2(\Omega')\) satisfying
\begin{equation}
    U(-\Delta)U^{-1} = -\Delta', \qquad U^* \Lambda' = \Lambda,
\end{equation}
where \(U^*\Lambda'\) denotes the pullback of \(\Lambda'\) by \(U\), given by \((U^*\Lambda')(f_1, \ldots, f_n) \coloneqq \Lambda'(Uf_1,\ldots,Uf_n)\). This notion of spectral--vertex equivalence is independent of the choice of eigenbasis on either drum.

\section{Rigidity}
\label{sec:rigidity}

We define a \textbf{rigid transformation} to be an isometry of $\R^d$, which includes reflections, and we write $E(d)$ for the group of rigid transformations of \(\R^d\). Two domains, or drums, are \textbf{congruent} if a rigid transformation maps one onto the other.

\begin{theorem}[Rigidity]
\label{thm:rigidity}
Fix some integer \(d \geq 1\). Let $\Omega, \Omega' \subset \R^d$ be bounded domains that are regular in capacity, and let $\lambda, \lambda'>0$. Two drums $(\Omega,\lambda)$ and $(\Omega',\lambda')$ are spectral--vertex equivalent for an integer \(n \geq 3\) if and only if they are congruent and $\lambda=\lambda'$.
\end{theorem}

Theorem~\ref{thm:rigidity} can be proved in several ways. Here, we show that the vertex forces the unitary relating the two drums to preserve disjointness and apply Arendt and Kennedy's theorem on disjointness-preserving operators \cite[Cor.~6.5]{AK}. A second, constructive proof follows from the reconstruction procedure (Corollary~\ref{cor:second}).

\begin{proof}
For the forward direction, suppose that $(\Omega, \lambda)$ and $(\Omega', \lambda')$ are spectral--vertex equivalent, with eigenbases \(\{u_k\}\) and \(\{u_k'\}\) chosen so that $\omega_k = \omega'_k$ and $\Lambda_{i_1 \cdots i_n} = \Lambda'_{i_1 \cdots i_n}$. The unitary \(U \colon L^2(\Omega)\to L^2(\Omega')\) with \(U u_k = u_k'\) intertwines the Laplace operators because \(\omega_k=\omega_k'\). Moreover, it is disjointness-preserving because it preserves the vertex. Indeed, suppose \(f,g \in X(\Omega)\) satisfy \(fg=0\). Let \(\phi \in C_c^\infty(\Omega')\) be arbitrary, and choose \(\chi \in C_c^\infty(\Omega')\) with \(\chi = 1\) on \(\operatorname{supp}(\phi)\). 

Because \(fg = 0\), we have \(\Lambda(f, g, U^{-1}\phi, U^{-1}\chi, \ldots, U^{-1}\chi) = 0\), where \(U^{-1}\chi\) appears \(n-3\) times. Since \(U^*\Lambda' = \Lambda\) and \(\chi = 1\) on \(\operatorname{supp}(\phi)\), it follows that \(\lambda'\int_{\Omega'}(Uf)(Ug) \, \phi \, dx = 0\) for every such \(\phi\). Since \(\lambda' > 0\) and \((Uf)(Ug) \in L^1(\Omega')\), it must be that \((Uf)(Ug) = 0\). This extends to all \(f, g \in L^2(\Omega)\) with \(fg = 0\), since any such \(f\) and \(g\) can be approximated in \(L^2\) by functions in \(C_c^\infty(\Omega)\) with disjoint supports.

By \cite[Cor.~6.5]{AK}, such a unitary \(U\) must have the form \(Uf = c (f\circ R)\), where \(R\in E(d)\) is a rigid transformation satisfying \(R\Omega' = \Omega\) and \(c \neq 0\) is a constant. Unitarity forces \(c=\pm1\), and evaluating the vertex at \(f_1=\cdots=f_n=f\geq0\) for some $f\not\equiv0$ gives \(\lambda=c^n\lambda'\), so \(\lambda=\lambda'\). The converse follows by taking \(u'_k = u_k \circ R\), where \(R \Omega' = \Omega\), and applying a change of variables.
\end{proof}

Regularity in capacity is needed for exact rigidity. To see why, let \(\Omega\) be any bounded domain, and let $\widetilde\Omega$ be its capacity-regular hull: the unique bounded domain regular in capacity that satisfies $\Omega \subset \widetilde \Omega \subset \overline{\Omega}$ and \(\operatorname{cap}(\widetilde \Omega \setminus \Omega) = 0\) \cite[Section~6]{AK}. Since \(\Omega\) and \(\widetilde\Omega\) have the same Dirichlet Laplacian \cite[Section~6]{AK}, \((\Omega,\lambda)\) and \((\widetilde\Omega, \lambda)\) are spectral--vertex equivalent. Yet, if \(\Omega\) is not regular in capacity, the two drums are not congruent. Applying Theorem~\ref{thm:rigidity} to the hulls of two arbitrary bounded domains gives the following corollary.

\begin{corollary}[Rigidity up to sets of zero capacity]
\label{cor:capacity}
Let \(\Omega, \Omega' \subset \R^d\) be arbitrary bounded domains with coupling constants \(\lambda, \lambda' > 0\), and let \(\widetilde\Omega, \widetilde{\Omega}'\) be their capacity-regular hulls. Then \((\Omega, \lambda)\) and \((\Omega', \lambda')\) are spectral--vertex equivalent if and only if \(\lambda = \lambda'\) and the hulls are congruent, that is, \(\widetilde{\Omega}' = R \widetilde\Omega\) for some \(R \in E(d)\). For any such \(R\), the domains \(\Omega'\) and \(R\Omega\) differ only by a set of zero capacity: \(\operatorname{cap}(\Omega' \setminus R\Omega) = \operatorname{cap}(R\Omega \setminus \Omega') = 0\).
\end{corollary}

Thus, the spectrum and the vertex determine an arbitrary bounded domain up to rigid transformation and sets of zero capacity, an ambiguity that cannot be removed. In this sense, the assumption of regularity in capacity is sharp; exact rigidity fails on every larger class of bounded domains.

\section{Reconstruction Procedure}
\label{sec:recon}

Theorem~\ref{thm:rigidity} shows that two drums with the same spectrum and vertex are congruent. Our main result shows that much more is true. Rather than comparing two given drums, we reconstruct a drum from its spectrum and vertex coefficients alone, with no prior knowledge of its shape.

The reconstruction is given by an explicit procedure whose only inputs are the eigenvalues $\{\omega_k\}$ and the \(n\)-vertex coefficients $\{\Lambda_{i_1 i_2 \cdots i_n}\}$ computed in some real orthonormal eigenbasis of the unknown drum \((\Omega, \lambda)\), and whose outputs are the coupling constant \(\lambda\) and the domain and its boundary, up to rigid transformation. The procedure never uses the eigenfunctions themselves; they appear only in the proofs.

Theorem~\ref{thm:rigidity} follows as an immediate consequence of the reconstruction procedure. Two spectral--vertex equivalent drums produce the same output, so they are congruent and have the same coupling constant (Corollary~\ref{cor:second}). The reconstruction thus provides a second, constructive proof of Theorem~\ref{thm:rigidity}, independent of Arendt and Kennedy's theorem on disjointness-preserving operators \cite[Cor.~6.5]{AK}.

Throughout, we use the following notation. Fix some integer \(n \geq 3\) and define the multi-index \(I \coloneqq (i_1, \ldots, i_{n-2}) \in \mathbb{N}^{n-2}\). For the remainder of the paper, we write
\begin{equation}
    \omega_I \coloneqq \omega_{i_1}+\cdots+\omega_{i_{n-2}}, \qquad u_I \coloneqq u_{i_1}\cdots u_{i_{n-2}}, \qquad [L]^{n-2} \coloneqq \{I \in \mathbb{N}^{n-2} : i_1, \ldots, i_{n-2} \leq L\}.
\end{equation}
The \(n\)-vertex coefficients can then be written as
\begin{equation}
    \Lambda_{Ijk} \coloneqq \Lambda_{i_1 \cdots i_{n-2} jk} = \lambda \int_\Omega u_I u_j u_k \, dx.
\end{equation}

Let $\ell^2\coloneqq\ell^2(\N)$ denote the space of square-summable real sequences. For each multi-index \(I \in \N^{n-2}\), we define the \textbf{contracted vertex operator} $V_{I}$ on $\ell^2$ by
\begin{equation}
    (V_{I} \psi)_j \coloneqq \sum_{k}\Lambda_{Ijk} \, \psi_k,
\end{equation}
where \(\psi \coloneqq (\psi_k)_k \in \ell^2\). Let $W\colon \ell^2 \to \Hilb$ be the unitary map $W e_k \coloneqq u_k$, where \(\{e_k\}\) is the standard basis for \(\ell^2\). Since $u_I\in L^\infty(\Omega)$ by \eqref{eq:eigbound}, multiplication by $u_I$ defines a bounded operator on \(\Hilb\), which we denote by $M_{u_I}$. The operator $V_{I}$ can equivalently be defined as \(V_{I} = W^{-1}(\lambda M_{u_I}) W\). Hence, the operators $V_{I}$ are bounded, self-adjoint, and pairwise commuting. They are fully determined by the given data, since their matrix entries \(\langle e_j, V_I e_k \rangle = \Lambda_{Ijk}\) are the vertex coefficients.

\paragraph{Step 1: Candidate points.} We begin by simultaneously diagonalizing the commuting operators \(V_I\). Since they need not have proper joint eigenvectors in \(\ell^2\), we look for approximate joint eigenvalues. Precisely, an array $\xi \in \R^{\N^{n-2}}$ is an \textbf{approximate joint eigenvalue} of the family of operators $\{V_I\}$ if, for all $L \in \N$ and $\varepsilon > 0$, there exists a unit vector $\psi \in \ell^2$ such that
\begin{equation}
    \sum_{I\in[L]^{n-2}} \|(V_I - \xi_I) \psi\|^2 < \varepsilon.
\end{equation}
Such a vector \(\psi\) is called an \textbf{$(L, \varepsilon)$-approximate joint eigenvector} with eigenvalue $\xi$. Since there are infinitely many operators, the condition is imposed on finitely many at a time. Equivalently, with
\begin{equation}
    m_L(\xi) \coloneqq \inf_{\substack{\psi \in \ell^2 \\ \|\psi\|=1}} \left( \sum_{I\in[L]^{n-2}} \bigl\|(V_I-\xi_I)\psi\bigr\|^2 \right),
\end{equation}
an array \(\xi\) is an approximate joint eigenvalue if and only if $m_L(\xi) = 0$ for every $L\in\N$. We define the set of \textbf{labels} or \textbf{candidate points} to be
\begin{equation}
    \Sigma \coloneqq \left\{\xi \in \R^{\N^{n-2}} : m_L(\xi) = 0 \ \text{ for all } L \in \N\right\}.
\end{equation}
In other words, $\Sigma$ is the approximate joint point spectrum of the commuting family $\{V_I\}$. It is computed from the operators \(V_I\), and hence from the vertex coefficients alone. 

To see why the elements of \(\Sigma\) label the points of the drum, recall that \(V_I = W^{-1} (\lambda M_{u_I}) W\). Through \(W\), each \(V_I\) corresponds in position space to the multiplication operator \(\lambda M_{u_I}\). When acting on a function concentrated near a point \(x \in \Omega\), this operator behaves essentially like multiplication by the number \(\lambda u_I(x)\). Functions concentrated near any point \(x \in \Omega\) are thus approximate joint eigenvectors of the operators \(\lambda M_{u_I}\), and hence of the operators \(V_I\), with approximate joint eigenvalues \(\lambda u_I(x)\). Consequently, \(\Sigma\) contains the array \(\iota(x) \coloneqq \{\lambda u_I(x)\}_{I \in \N^{n-2}}\) for every \(x \in \Omega\). In fact, Proposition~\ref{prop:sigma} shows that \(\Sigma = \overline{\iota(\Omega)}\), the closure of \(\iota(\Omega)\) in the product topology. The remaining elements in \(\Sigma \setminus \iota(\Omega)\) are the limits of \(\iota(x)\) as \(x\) approaches \(\Gamma\).

\paragraph{Step 2: Local distances, dimension, and coupling constant.} For any \(\xi, \eta \in \Sigma\) and \(t > 0\), define
\begin{equation}
    \kappa_t(\xi, \eta) \coloneqq \sum_{I \in \N^{n-2}} e^{-t \omega_I} \, \xi_I \, \eta_I.
\end{equation}
By Lemma~\ref{lem:pairing}, this series converges. To understand the meaning of \(\kappa_t\), consider the labels \(\xi = \iota(x)\) and \(\eta = \iota(y)\) of two points \(x, y \in \Omega\). Lemma~\ref{lem:pairing} gives \(\kappa_t(\iota(x), \iota(y)) = \lambda^2 p_t(x,y)^{n-2}\), where \(p_t\) is the Dirichlet heat kernel of \(\Omega\). Thus, up to the constant \(\lambda^2\) and the power \(n-2\), \(\kappa_t\) gives the Dirichlet heat kernel between any two points of \(\Omega\), computed from their labels in \(\Sigma\) and the Dirichlet eigenvalues alone.

Euclidean distances can be read off from the short-time behaviour of the heat kernel. If the segment \([x,y]\) lies in \(\Omega\), then \(p_t(x,y)\) behaves like the free heat kernel \((4\pi t)^{-d/2} \exp(-|x-y|^2/(4t))\) as \(t \to 0\). By \eqref{eq:asymp}, its logarithm in the limit as \(t \to 0\) gives the squared distance \(|x-y|^2\). Accordingly, we define
\begin{equation}
    \rho(\xi, \eta)^2 \coloneqq \liminf_{t \to 0} \left( -\frac{4t}{n-2} \log \kappa_t(\xi, \eta) \right).
\end{equation}
Lemma~\ref{lem:pairing} shows that \(\rho\) takes values in \([0, \infty]\), and Lemma~\ref{lem:rho} shows that \(\rho(\iota(x), \iota(y)) = |x-y|\) whenever \([x,y] \subset \Omega\). Thus, \(\rho\) recovers Euclidean distances locally.

The dimension is determined by the eigenvalues through the heat-trace form of Weyl's law~\eqref{eq:weyl},
\begin{equation}
    d=\lim_{t\to0}\frac{2}{\log(1/t)}\log\left(\sum_ke^{-t\omega_k}\right).
\end{equation}

We also recover the coupling constant as
\begin{equation}
    \hat\lambda \coloneqq \sup_{\xi\in\Sigma}\left(\limsup_{t \to 0}\left((4\pi t)^{d(n-2)/2} \kappa_t(\xi,\xi)\right)^{1/2}\right).
\end{equation}
Proposition~\ref{prop:coupling} shows that $\hat\lambda = \lambda$.

\paragraph{Step 3: Interior points and distance to the boundary.} We now have the set \(\Sigma\) of labels and a notion of distance on it. However, not every label in \(\Sigma\) corresponds to a point of \(\Omega\). Since $\Sigma = \overline{\iota(\Omega)}$, some are only limits of such labels as the points approach the boundary. This step determines which elements of \(\Sigma\) actually label points of \(\Omega\), and how far each such point lies from the boundary \(\Gamma\). Both follow once we determine the distance to the boundary, which we find using the fact that the boundary acts as a heat sink. At every interior point \(x \in \Omega\), the Dirichlet heat kernel \(p_t(x,x)\) is smaller than the free one. Their relative difference \(1-(4\pi t)^{d/2}p_t(x,x)\) decays like \(\exp(-\dist(x, \Gamma)^2/t)\) to leading exponential order as \(t \to 0\). This is the \textit{principle of not feeling the boundary} (Theorem~\ref{prop:distance}). Accordingly, for any \(\xi \in \Sigma\), we define
\begin{equation}
    \hat D_t(\xi)\coloneqq1-(4\pi t)^{d/2}\left(\frac{\kappa_t(\xi,\xi)}{\hat\lambda^2}\right)^{1/(n-2)},
    \qquad
    \hat\delta(\xi)^2\coloneqq\liminf_{t\to0}\bigl(-t\log\hat D_t(\xi)\bigr).
\end{equation}
For any label \(\xi = \iota(x)\) of a point \(x \in \Omega\), Corollary~\ref{cor:interior} shows that $\hat\delta(\xi) = \dist(x, \Gamma) > 0$ is the distance to the boundary. However, for a boundary cluster point $\xi \in \Sigma \setminus \iota(\Omega)$, Proposition~\ref{prop:cluster} shows that $\hat\delta(\xi) = 0$. Hence, the set of reconstructed interior points of \(\Omega\), $\mathcal{X} \coloneqq \{\xi \in \Sigma : \hat\delta(\xi) > 0\}$, is exactly $\iota(\Omega)$, with Corollary~\ref{cor:interior} showing that $\iota\colon \Omega \to \mathcal{X}$ is a homeomorphism.

\paragraph{Step 4: Embedding.} The preceding steps recover the set \(\mathcal{X}\) of labelled points, the distance \(\rho\) between them, and the distance \(\hat\delta\) from each to the boundary. What remains is to place these labelled points in \(\R^d\). Since \(\rho\) is only guaranteed to agree with Euclidean distance locally, we first embed small pieces of \(\mathcal{X}\) into \(\R^d\) separately. We then align these embeddings on their overlaps and glue them into a single map \(\mathcal{X} \to \R^d\), whose image is a congruent copy of \(\Omega\). 

These small pieces are \(\rho\)-balls, each with a radius equal to the distance from its centre to the boundary. For any $\xi \in \mathcal{X}$ and $r > 0$, let $B_\rho(\xi, r) \coloneqq \{\eta \in \mathcal{X} : \rho(\xi, \eta) < r\}$. We call $U_\xi \coloneqq B_\rho(\xi, \hat\delta(\xi))$ the \textbf{canonical piece} at $\xi$. By Lemma~\ref{lem:ball}, each canonical piece \(U_{\iota(x)}\) is the image under \(\iota\) of \(B(x, \dist(x, \Gamma))\), the largest ball centred at \(x\) and contained in \(\Omega\). 

To embed a canonical piece into \(\R^d\), we require a map that preserves \(\rho\). We call such a map a \textbf{flat chart} at \(\xi\), that is, a map $g_\xi \colon U_\xi \to \R^d$ satisfying
\begin{equation}
    |g_\xi(\eta)-g_\xi(\eta')| = \rho(\eta, \eta') \quad \text{for all } \eta, \eta' \in U_\xi.
\end{equation}
Lemma~\ref{lem:flat} shows that flat charts exist and that any two centred at the same point differ only by a rigid transformation. A flat chart can be computed from \(\rho\) in the following way. Fix any \(\xi \in \mathcal X\) and choose labels \(a_0, \ldots, a_d \in U_\xi\) for which the matrix
\begin{equation}
    G_{ij} \coloneqq \frac{1}{2} \left(\rho(a_0, a_i)^2 + \rho(a_0, a_j)^2 - \rho(a_i, a_j)^2\right), \qquad 1 \leq i, j \leq d,
\end{equation}
is positive definite. By Schoenberg's criterion~\cite{Sc}, their \(\rho\)-distances coincide with those of \(d+1\) affinely independent points of \(\R^d\). Next, choose vectors \(v_1, \ldots, v_d \in \R^d\) whose Gram matrix is \(G\). This can be done, for instance, by Cholesky decomposition. Since \(G\) is positive definite, these vectors form a basis of \(\R^d\). Then, for every \(\eta \in U_\xi\), define \(g_\xi(\eta)\) to be the unique \(z \in \R^d\) satisfying
\begin{equation}
\label{eq:chart}
    \langle v_i, z \rangle = \frac{1}{2} \left( \rho(a_0, a_i)^2 + \rho(a_0, \eta)^2 - \rho(a_i, \eta)^2 \right), \qquad 1 \leq i \leq d.
\end{equation}
By Lemma~\ref{lem:flat}, such labels \(a_0, \ldots, a_d\) exist and \(g_\xi\) is a flat chart. Proposition~\ref{prop:charts} shows how to align flat charts on their overlaps and glue them into a single map \(\mathcal{X} \to \R^d\). 

The glued map does not necessarily preserve \(\rho\) between all labels in \(\mathcal{X}\), since \(\rho\) agrees with Euclidean distance only locally. It does, however, always preserve \(\rho\) near each label. We call a map $\Theta \colon \mathcal{X} \to \R^d$ a \textbf{local $\rho$-isometry} if, for every $\xi \in \mathcal{X}$, there exists a radius $r > 0$ with
\begin{equation}
    |\Theta(\eta)-\Theta(\eta')| = \rho(\eta, \eta') \quad \text{for all } \eta, \eta' \in B_\rho(\xi, r).
\end{equation}
Proposition~\ref{prop:charts} shows that the glued map is a local \(\rho\)-isometry, and Proposition~\ref{prop:embedding} shows that the image of \(\mathcal{X}\) under any local \(\rho\)-isometry \(\Theta\) is a congruent copy of \(\Omega\), that is, \(\Theta(\mathcal{X}) = R\Omega\) for some rigid transformation \(R \in E(d)\).

\paragraph{Step 5: Domain and boundary.} Using any local \(\rho\)-isometry \(\Theta\), define the map \(\hat{F}\colon \R^d \to \R\) by
\begin{equation}
    \hat F(y) \coloneqq \sup_{\xi \in \mathcal{X}} \left(\hat\delta(\xi) - |y-\Theta(\xi)|\right).
\end{equation}
By Proposition~\ref{prop:boundary}, \(\hat F\) is the signed distance to \(R\Gamma\). It is positive inside \(R\Omega\), zero on \(R\Gamma\), and negative elsewhere. We therefore define
\begin{align}
    \hat\Omega &\coloneqq \left\{y \in \R^d : \hat F(y) > 0\right\} = \bigcup_{\xi \in \mathcal{X}} B\left(\Theta(\xi), \hat \delta(\xi)\right), \\ \hat\Gamma &\coloneqq \left\{y \in \R^d : \hat F(y) = 0 \right\},
\end{align}
so that \(\hat\Omega = R\Omega\) and \(\hat\Gamma = R\Gamma\). 

The outputs of the procedure are \(\hat\lambda = \lambda\), \(\hat\Omega = R\Omega\), and \(\hat\Gamma = R\Gamma\). Using only the eigenvalues and vertex coefficients, the procedure recovers the coupling constant, as well as the domain \(\Omega\) and its boundary \(\Gamma\) up to rigid transformation. Together, the results cited in Steps~1--5 establish the following theorem.

\begin{theorem}[Reconstruction]
\label{thm:recon}
Let $\Omega \subset \R^d$ be a bounded domain that is regular in capacity, and let $\lambda > 0$. For any fixed integer \(n \geq 3\), each step of the reconstruction procedure outlined above is well-defined and uses only the given eigenvalues and vertex coefficients. Moreover,
\begin{enumerate}[label=\textup{(\roman*)}]
    \item The recovered coupling constant satisfies $\hat\lambda = \lambda$.
    \item The map $\iota\colon \Omega \to \mathcal{X}$, where $\iota(x) \coloneqq \{\lambda u_I(x)\}_{I \in \N^{n-2}}$, is a homeomorphism. In particular, $\mathcal{X} = \iota(\Omega)$.
    \item For every $x\in\Omega$, the \(\liminf\) defining $\hat\delta(\iota(x))$ is a limit and $\hat\delta(\iota(x)) = \dist(x, \Gamma)$.
    \item For any local $\rho$-isometry $\Theta$, there exists a unique rigid transformation $R\in E(d)$ such that $\Theta(\iota(x)) = Rx$ for all $x\in\Omega$. In particular, \(\Theta(\mathcal{X}) = R\Omega\).
    \item The function $\hat F\colon \R^d \to \R$ equals $F \circ R^{-1}$, where $F$ is the signed distance to $\Gamma$, positive inside \(\Omega\). Hence, $\hat \Omega = \Theta(\mathcal{X}) = R\Omega$ and $\hat\Gamma = R\Gamma$.
\end{enumerate}
\end{theorem}

The proof is given in Section~\ref{sec:proof}. Two corollaries follow immediately. 

\begin{corollary}[Rigidity from reconstruction]
\label{cor:second}
The rigidity statement of Theorem~\ref{thm:rigidity}
is a consequence of the reconstruction theorem (Theorem~\ref{thm:recon}).
\end{corollary}
 
\begin{corollary}[Reconstruction up to sets of zero capacity]
\label{cor:hull}
Let $\Omega \subset \R^d$ be an arbitrary bounded domain with coupling constant \(\lambda > 0\). The reconstruction procedure, applied to the eigenvalues and vertex coefficients of $(\Omega,\lambda)$, recovers the coupling constant $\lambda$, the capacity-regular hull \(\widetilde\Omega\) of \(\Omega\), and its boundary $\partial\widetilde\Omega$ up to rigid transformation.
\end{corollary}

\section{The Heat Kernel and the Distance to the Boundary}
\label{ssec:required}

The reconstruction procedure makes extensive use of the Dirichlet heat kernel $p_t(x,y)$, which measures the temperature at $y$ after time $t$ when a unit of heat is released at $x$, with the boundary kept at zero temperature. This section presents the properties of \(p_t\) needed for the reconstruction. Step~2 uses its eigenfunction expansion, its Gaussian behaviour at short times, and Weyl's law, while Step~3 uses the \textit{principle of not feeling the boundary}, which we prove for every bounded domain regular in capacity.

Throughout this section, $\Omega \subset \R^d$ is a bounded open set with boundary $\Gamma$. Unless otherwise stated, no boundary regularity condition is assumed.

\subsection{Eigenfunctions and the Heat Kernel}
\label{sssec:facts}

Let $G_t(r) \coloneqq (4\pi t)^{-d/2}e^{-r^2/(4t)}$ denote the free heat kernel on $\R^d$. By domain monotonicity \cite[\S 2.1]{Da}, the Dirichlet heat kernel is bounded above by the free one,
\begin{equation}\label{eq:domination}
    0\leq p_t(x,y)\leq G_t(|x-y|) \quad \text{for all } x, y \in \Omega \text{ and } t > 0.
\end{equation}
Away from the boundary, the Dirichlet heat kernel is also bounded below in terms of the free heat kernel. Specifically, if \([x,y] \subset \Omega\) and \(\delta \coloneqq \dist([x,y], \Gamma) > 0\), van den Berg's lower bound \cite[Thm.~1.1]{vdB} gives, for every \(t>0\),
\begin{equation}\label{eq:vdB}
    p_t(x,y)\geq G_t(|x-y|)\left(1-P_d(\delta^2/t) \, e^{-\delta^2/t}\right), \qquad P_d(s) \coloneqq \sum_{j=1}^d \frac{2^j s^{j-1}}{(j-1)!}.
\end{equation}
Together with the upper bound~\eqref{eq:domination}, we obtain, for such \(x\) and \(y\),
\begin{equation}\label{eq:asymp}
    \lim_{t \to 0} \left((4\pi t)^{d/2}e^{|x-y|^2/(4t)}p_t(x,y)\right) = 1,
    \qquad
    \lim_{t \to 0} \left(-4t\log p_t(x,y)\right) = |x-y|^2.
\end{equation}
This includes the case $x=y$, with $\delta=\dist(x,\Gamma)$. In particular, $(4\pi t)^{d/2}p_t(x,x)\to1$, and $p_t(x,x)>0$ for all sufficiently small $t$.

Each eigenfunction $u_k$ is smooth by interior elliptic regularity. For $x\in\Omega$ and $t>0$, Bessel's inequality for $p_t(x,\cdot)$ and \eqref{eq:domination} give
\begin{equation}
    \sum_k e^{-2t\omega_k}u_k(x)^2 \leq \int_\Omega p_t(x,y)^2 \, dy \leq (8\pi t)^{-d/2}.
\end{equation}
Keeping only the $k$-th term and choosing $t = d/(4\omega_k)$ gives
\begin{equation}\label{eq:eigbound}
    |u_k(x)|^2 \leq \left(\frac{e \omega_k}{2 \pi d}\right)^{d/2}.
\end{equation}
Integrating the Bessel inequality over $\Omega$ and rescaling \(t\) gives the following heat-trace bounds:
\begin{equation}\label{eq:trace}
    \sum_k e^{-t \omega_k} \leq \frac{|\Omega|}{(4\pi t)^{d/2}}, \qquad \sum_k \omega_k^{d/2} e^{-t \omega_k} < \infty.
\end{equation}
By these bounds and the Weierstrass M-test, the series
\begin{equation}\label{eq:expansion}
    p_t(x,y) = \sum_{k \in \N} e^{-t\omega_k} u_k(x) u_k(y),
    \qquad
    p_t(x,y)^{n-2} = \sum_{I \in \N^{n-2}} e^{-t\omega_I} u_I(x) u_I(y)
\end{equation}
converge absolutely and uniformly on $\Omega\times\Omega$ for every $t>0$. Integrating this expansion of the Dirichlet heat kernel on the diagonal gives the heat trace:
\begin{equation}
    \sum_{k} e^{-t\omega_k} = \sum_{k} e^{-t\omega_k} \int_\Omega u_k(x)^2 \, dx = \int_\Omega p_t(x, x) \, dx.
\end{equation}

By \eqref{eq:domination} and \eqref{eq:asymp}, $(4\pi t)^{d/2}p_t(x, x)$ takes values in $[0, 1]$ and tends to $1$ for every $x \in \Omega$. Since $\Omega$ is bounded, dominated convergence yields the heat-trace form of Weyl's law:
\begin{equation}\label{eq:weyl}
    \lim_{t \to 0} (4\pi t)^{d/2} \sum_k e^{-t \omega_k} = |\Omega|.
\end{equation}

\subsection{The Distance to the Boundary}

For any \(x \in \Omega\) and \(t > 0\), the quantity 
\begin{equation}
    D_t(x) \coloneqq 1 - (4\pi t)^{d/2} p_t(x,x)
\end{equation}
measures the relative difference between the free and Dirichlet heat kernels on the diagonal. On the half-space $H = \{x_d > 0\}$, the method of images yields $D_t(x) = \exp(-\dist(x, \partial H)^2/t)$ exactly. The following theorem shows that \(D_t\) has the same short-time exponential decay rate on every bounded open set that is regular in capacity.
 
\begin{theorem}[Principle of not feeling the boundary]
\label{prop:distance}
Let $\Omega$ be regular in capacity. Then $D_t > 0$ for every $t>0$, and
\begin{equation}
  \lim_{t \to 0} \, \sup_{x \in \Omega} \, \bigl|t\log D_t(x) + \dist(x, \Gamma)^2\bigr| = 0.
\end{equation}
In particular, $\lim_{t \to 0}(-t\log D_t(x)) = \dist(x, \Gamma)^2$ for every $x \in \Omega$.
\end{theorem}

The lower bound \(-t\log D_t(x) \geq \dist(x, \Gamma)^2 - o(1)\) says that the fraction of heat lost to the boundary is at most of order \(\exp(-\dist(x,\Gamma)^2/t)\), since heat must reach the boundary before it can be absorbed. This bound follows from van den Berg's inequality \eqref{eq:vdB}. Conversely, the upper bound \(-t\log D_t(x) \leq \dist(x, \Gamma)^2 + o(1)\) says that the fraction lost is also at least of this order. For this to hold, Brownian motion started at \(x \in \Omega\) must have a positive probability of hitting the complement of \(\Omega\) near the part of the boundary closest to \(x\). Regularity in capacity guarantees this through the hitting estimate of Lemma~\ref{P:hit}.

The \textit{principle of not feeling the boundary} goes back to Kac \cite{Ka}. Van den Berg gave a proof of the pointwise diagonal limit
for Euclidean domains satisfying \(\Omega = \operatorname{int} \overline{\Omega}\) \cite[Thm.~1.2]{vdB}. Under the same condition, Norris later proved the off-diagonal analogue on Lipschitz Riemannian manifolds \(M\), with uniform convergence on compact subsets of \(M\times M\) \cite[Thm.~1.2]{No}. Our theorem extends the diagonal result to all bounded open sets regular in capacity, a condition less restrictive than $\Omega = \operatorname{int} \overline{\Omega}$ in the Euclidean setting. We give the proof in Appendix~\ref{app:distance}.

Regularity in capacity is sharp. Suppose that the complement of \(\Omega\) has zero capacity in a neighbourhood of some boundary point \(z \in \Gamma\). Then Brownian motion almost surely never hits that part of the complement, so no heat is absorbed there. For points \(x \in \Omega\) close to \(z\), the deficit \(D_t(x)\) is therefore governed by more distant parts of the boundary, and \(-t \log D_t(x)\) tends to a limit larger than \(\dist(x, \Gamma)^2\).

\section{Proof of the Reconstruction Theorem}
\label{sec:proof}

The proofs for Steps 1 and 2 require only that $\Omega$ be open and bounded. The proofs for Step 3 require additionally that \(\Omega\) be regular in capacity, and the proofs for Steps 4 and 5 also require connectedness.

\subsection{Step 1: Candidate Points}
\label{ssec:points}
 
\begin{proposition}[Candidate points]
\label{prop:sigma}
Define the map \(\iota \colon \Omega \to \R^{\N^{n-2}}\) by \(\iota(x) = \{\lambda u_I(x)\}_{I \in \N^{n-2}}\). Then $\Sigma = \overline{\iota(\Omega)}$, the closure being taken in $\R^{\N^{n-2}}$ with the product topology.
\end{proposition}

\begin{proof}
For any $\xi \in \R^{\N^{n-2}}$ and $L\in\N$, define
\begin{equation}
    h_L(x) \coloneqq \sum_{I \in [L]^{n-2}}(\lambda u_I(x)-\xi_I)^2.
\end{equation}
Since $W$ is unitary and $V_I = W^{-1}(\lambda M_{u_I})W$,
\begin{equation}
    m_L(\xi) = \inf_{\substack{f \in \Hilb \\ \|f\|_2 = 1}} \left(\int_\Omega h_L(x) f(x)^2 \, dx\right) = \inf_{x \in \Omega} h_L(x).
\end{equation}
The second equality follows from the continuity of $h_L$, by taking \(f\) to be normalized indicator functions of sufficiently small balls in $\Omega$. Hence, $m_L(\xi) = 0$ for every $L$ if and only if, for every $L \in \N$ and $\varepsilon > 0$, there exists some $x \in \Omega$ such that \(h_L(x) < \varepsilon\). Since every finite subset of \(\mathbb N^{n-2}\) is contained in some \([L]^{n-2}\), this is precisely the condition that \(\xi\) belongs to the closure of \(\iota(\Omega)\) in the product topology.
\end{proof}

\subsection{Step 2: Local Distances, Dimension, and Coupling Constant}

Since \(0 < |\Omega| < \infty\), taking the logarithm on both sides of \eqref{eq:weyl} gives the formula for $d$ in Step~2.

\begin{lemma}
\label{lem:pairing}
For every $t>0$, the series defining $\kappa_t$ converges absolutely and uniformly on $\Sigma\times\Sigma$ to a continuous function satisfying \(0 \leq \kappa_t \leq \lambda^2(4\pi t)^{-d(n-2)/2}\) and \(\kappa_t(\iota(x), \iota(y)) = \lambda^2 p_t(x,y)^{n-2}\) for all \(x, y \in \Omega\). In particular, $\rho$ takes values in $[0,\infty]$.
\end{lemma}

\begin{proof}
By \eqref{eq:eigbound}, the upper bound
\begin{equation}
    |\xi_I| \leq \lambda \prod_{m = 1}^{n-2} \left(\frac{e\omega_{i_m}}{2\pi d}\right)^{d/4}
\end{equation}
holds for any $\xi \in \iota(\Omega)$. By Proposition~\ref{prop:sigma}, it also holds on $\Sigma = \overline{\iota(\Omega)}$. Therefore,
\begin{equation}
    \sum_I e^{-t\omega_I} |\xi_I \eta_I| \leq \lambda^2 \left( \sum_k e^{-t\omega_k} \left(\frac{e\omega_k}{2\pi d}\right)^{d/2} \right)^{n-2} < \infty,
\end{equation}
uniformly for all $\xi, \eta \in \Sigma$, where the right-hand side is finite by \eqref{eq:trace}. Each summand is continuous in the product topology, so the sum is continuous as well. For all $x,y\in\Omega$, \eqref{eq:expansion} and \eqref{eq:domination} give
\begin{equation}
    \kappa_t(\iota(x),\iota(y)) =\lambda^2 \sum_I e^{-t\omega_I} u_I(x) u_I(y) = \lambda^2p_t(x,y)^{n-2} \leq \lambda^2(4\pi t)^{-d(n-2)/2}.
\end{equation}
By Proposition~\ref{prop:sigma}, $\iota(\Omega)\times\iota(\Omega)$ is dense in $\Sigma\times\Sigma$. Continuity then extends both bounds to $\Sigma \times \Sigma$. The upper bound gives
\begin{equation}
    -\frac{4t}{n-2}\log \kappa_t \geq -\frac{8t}{n-2}\log\lambda+2dt\log(4\pi t).
\end{equation}
The right-hand side tends to zero in the limit as \(t \to 0\). Hence, \(\rho\) is nonnegative.
\end{proof}

\begin{lemma}[Local distance]
\label{lem:rho}
For all $x, y\in\Omega$, $\rho(\iota(x), \iota(y)) \geq |x-y|$, with equality if $[x, y] \subset \Omega$. Moreover, $\iota$ is continuous and injective.
\end{lemma}

\begin{proof} 
By Lemma~\ref{lem:pairing},
\begin{equation}
    -\frac{4t}{n-2}\log \kappa_t(\iota(x),\iota(y)) = -4t\log p_t(x,y)-\frac{8t}{n-2}\log\lambda.
\end{equation}
The term involving $\lambda$ tends to zero. By \eqref{eq:domination}, the inequality $\rho(\iota(x),\iota(y))\geq|x-y|$ follows immediately. If $[x,y] \subset \Omega$, \eqref{eq:asymp} then gives equality. Injectivity follows from the fact that $\rho(\iota(x),\iota(x))=0$. Every $\lambda u_I$ is continuous, so $\iota$ is continuous in the product topology.
\end{proof}
 
\begin{proposition}[Coupling constant]
\label{prop:coupling}
$\hat\lambda=\lambda$. Consequently, for all $\xi\in\Sigma$ and $t>0$, \(\hat D_t(\xi)\) takes values in \([0, 1]\). Moreover, for all \(x \in \Omega\) and $t>0$, $\hat D_t(\iota(x)) = D_t(x)$.
\end{proposition}

\begin{proof}
For any $\xi \in \Sigma$ and $t>0$, Lemma~\ref{lem:pairing} gives $0 \leq (4\pi t)^{d(n-2)/2} \kappa_t(\xi, \xi) \leq \lambda^2$. Taking the square root, the limsup as $t\to0$, and the supremum over $\xi$ gives $\hat\lambda \leq \lambda$. To show equality, fix any $x\in\Omega$. Lemma~\ref{lem:pairing} and~\eqref{eq:asymp} with $y=x$ give
\begin{equation}
    \lim_{t \to 0} \left((4\pi t)^{d(n-2)/2} \kappa_t(\iota(x), \iota(x))\right) = \lambda^2 \, \lim_{t \to 0} \left((4\pi t)^{d/2} p_t(x,x) \right)^{n-2} = \lambda^2.
\end{equation}
The supremum defining $\hat\lambda$ must then be at least $\lambda$, proving equality. Additionally, the two-sided bound above gives $\hat D_t(\xi) \in [0, 1]$. Finally, substituting $\kappa_t(\iota(x), \iota(x)) = \lambda^2p_t(x, x)^{n-2}$ gives $\hat D_t(\iota(x)) = D_t(x)$.
\end{proof}
 
\subsection{Step 3: Interior Points and Distance to the Boundary}
\label{ssec:wall}
 
\begin{proposition}[Boundary cluster points]
\label{prop:cluster}
Let $y_m\in\Omega$ be a sequence with $y_m \to z \in \Gamma$ and $\iota(y_m) \to \xi$ in $\R^{\N^{n-2}}$. Then $\xi \in \Sigma$, and
\begin{equation}
  \lim_{t\to 0}\bigl(-t\log\hat D_t(\xi)\bigr)=0 .
\end{equation}
In particular, $\hat\delta(\xi)=0$.
\end{proposition}

\begin{proof}
By Proposition~\ref{prop:sigma}, $\xi\in\Sigma$. For each fixed $t>0$, continuity of $\kappa_t$ and Proposition~\ref{prop:coupling} give
\begin{equation}
    \hat D_t(\xi)
    =\lim_{m\to\infty}\hat D_t(\iota(y_m))
    =\lim_{m\to\infty}D_t(y_m).
\end{equation}
By Theorem~\ref{prop:distance}, there is a function $\beta$ with $\beta(t) \to 0$ as $t \to 0$ such that $-t\log D_t(y) \leq \dist(y, \Gamma)^2 + \beta(t)$ for all $y\in\Omega$. Since $\dist(y_m,\Gamma)\leq|y_m-z|\to0$, letting $m\to\infty$ at a fixed $t$ gives $-t\log\hat D_t(\xi)\leq\beta(t)$. Additionally, $\hat D_t(\xi)\leq1$, so $-t\log\hat D_t(\xi)\geq0$. Thus, the limit is zero, and $\hat\delta(\xi)=0$.
\end{proof}
 
\begin{corollary}[Interior points]
\label{cor:interior}
$\mathcal{X} = \iota(\Omega)$, and $\iota \colon \Omega \to \mathcal{X}$ is a homeomorphism. Moreover, for every $x\in\Omega$,
\begin{equation}
    \lim_{t\to0}\bigl(-t\log\hat D_t(\iota(x))\bigr)=\dist(x,\Gamma)^2,
\end{equation}
so $\hat\delta(\iota(x))=\dist(x,\Gamma)$.
\end{corollary}
 
\begin{proof}
For any $x\in\Omega$, Proposition~\ref{prop:coupling} and Theorem~\ref{prop:distance} give \(\hat\delta(\iota(x)) = \dist(x, \Gamma) > 0\). Thus, $\iota(\Omega) \subset \mathcal{X}$, and the liminf is a limit at every such point. Conversely, let $\xi \in \Sigma \setminus \iota(\Omega)$. By Proposition~\ref{prop:sigma}, there exists a sequence $y_m \in \Omega$ with $\iota(y_m) \to \xi$. Since $\overline \Omega$ is compact, we may pass to a subsequence such that $y_m \to z$ for some $z \in \overline \Omega$. If $z \in \Omega$, continuity of $\iota$ would give $\xi=\iota(z)$, which is excluded. Therefore, $z\in\Gamma$, and Proposition~\ref{prop:cluster} gives $\hat\delta(\xi)=0$. Hence, $\xi\notin\mathcal{X}$, proving that $\mathcal{X}=\iota(\Omega)$.
 
By Lemma~\ref{lem:rho}, $\iota$ is continuous and injective, so it remains to show that $\iota^{-1}$ is continuous. Since $\mathcal{X}$ is metrizable, it suffices to consider sequences. Let $y_m \in \Omega$ be a sequence with $\iota(y_m) \to \iota(x)$ for some \(x \in \Omega\). Since $\overline\Omega$ is compact, the sequence $(y_m)$ has subsequential limits in $\overline \Omega$. Observe that such a limit cannot be in $\Gamma$. Otherwise, \(\hat{\delta}(\iota(x)) = 0\) by Proposition~\ref{prop:cluster}, which contradicts \(\hat\delta(\iota(x)) > 0\). However, any such limit in $\Omega$ must equal $x$ by continuity and injectivity of $\iota$. Thus, $x$ is the unique subsequential limit of $(y_m)$. Compactness of $\overline \Omega$ then gives $y_m\to x$.
\end{proof}

\subsection{Step 4: Embedding}
\label{ssec:embedding}

\begin{lemma}[Canonical pieces]
\label{lem:ball}
Let $x \in \Omega$ and $0 < r \leq \dist(x,\Gamma)$. Then $\iota$ maps $B(x, r)$ $\rho$-isometrically onto \(B_\rho(\iota(x), r) = \iota(B(x, r))\). In particular, the canonical piece at $\xi = \iota(x)$ is given by $U_{\iota(x)} = \iota(B(x, \dist(x, \Gamma)))$.
\end{lemma}

\begin{proof}
By Corollary~\ref{cor:interior}, $\mathcal{X} = \iota(\Omega)$ and $\hat\delta(\iota(x)) = \dist(x, \Gamma)$. Since $B(x, r) \subset \Omega$ is convex, Lemma~\ref{lem:rho} gives $\rho(\iota(y), \iota(y')) = |y-y'|$ for all $y, y' \in B(x, r)$. In particular, $\iota(B(x, r)) \subset B_\rho(\iota(x), r)$. The inequality of Lemma~\ref{lem:rho} gives the reverse inclusion. Hence, \(B_\rho(\iota(x), r) = \iota(B(x, r))\). Taking $r = \dist(x, \Gamma) = \hat\delta(\iota(x))$ gives $U_{\iota(x)} = \iota(B(x, \dist(x, \Gamma)))$.
\end{proof}

\begin{lemma}[Flat charts]
\label{lem:flat}
Flat charts exist at every $\xi \in \mathcal{X}$. The restriction of \(\iota^{-1}\) to \(U_\xi\) is one such chart. More generally, let $g$ be any flat chart at some $\xi$. Then \(g\) differs from \(\iota^{-1}\) by a unique rigid transformation on \(U_\xi\), that is, $g = R \circ \iota^{-1}|_{U_\xi}$ for a unique $R\in E(d)$. Moreover, the labels \(a_0, \ldots, a_d\) as required in Step~4 exist, and the map \(g_\xi\) constructed there is a flat chart.
\end{lemma}

\begin{proof}
Fix any $\xi = \iota(x) \in \mathcal{X}$. By Lemma~\ref{lem:ball}, $U_\xi = \iota(B(x, \dist(x, \Gamma)))$ and $\iota$ is $\rho$-isometric on $B(x,\dist(x,\Gamma))$. Hence, $\iota^{-1}|_{U_\xi}$ is a flat chart. If $g$ is any flat chart at $\xi$, then $g \circ \iota$ preserves distances on $B(x,\dist(x,\Gamma))$. Lemma~\ref{lem:trilateration} then gives a unique $R \in E(d)$ with $g = R \circ \iota^{-1}$ on $U_\xi$.

For the construction in Step~4, write \(\xi = \iota(x)\), \(a_k = \iota(x_k)\), and \(\eta = \iota(y)\), where \(x \in \Omega\) and \(x_k, y \in B(x, \dist(x, \Gamma))\). By Lemma~\ref{lem:ball}, \(\iota\) maps \(B(x, \dist(x, \Gamma))\) \(\rho\)-isometrically onto \(U_\xi\). Thus, the polarization identity gives
\begin{equation} 
\label{eq:gram}
    G_{ij} = \frac{1}{2} \left( |x_0 - x_i|^2 + |x_0 - x_j|^2 - |x_i - x_j|^2 \right) = \langle x_i - x_0, x_j - x_0 \rangle, \qquad 1 \leq i, j \leq d.
\end{equation}
Hence, \(G\) is positive definite if and only if \(x_0, \ldots, x_d\) are affinely independent. We can always choose such points because \(B(x, \dist(x, \Gamma))\) is a nonempty open set. For this choice, \(x_1-x_0, \ldots, x_d-x_0\) form a basis of \(\R^d\) and have the same Gram matrix as the vectors \(v_1, \ldots, v_d \in \R^d\) chosen in Step~4. The linear map \(L\) defined by \(L(x_i-x_0) = v_i\) is therefore orthogonal. By \eqref{eq:gram} with \(y\) instead of \(x_j\), the right-hand side of \eqref{eq:chart} equals \(\langle x_i - x_0, y - x_0 \rangle = \langle v_i, L(y - x_0) \rangle\). Since the \(v_i\) form a basis, the unique solution is \(g_\xi(\eta) = L(y-x_0)\). Thus, \(g_\xi\) is the composition of \(\iota^{-1}\) with a rigid transformation, and hence a flat chart.
\end{proof}

\begin{proposition}[Gluing flat charts]
\label{prop:charts}
Fix a flat chart $g_\xi$ at each $\xi \in \mathcal{X}$, and let $R_\xi \in E(d)$ be the rigid transformation of Lemma~\ref{lem:flat}, satisfying $g_\xi = R_\xi \circ \iota^{-1}$ on $U_\xi$.
\begin{enumerate}[label=\textup{(\alph*)}]
    \item If $U_\xi \cap U_{\xi'} \neq \emptyset$, then $T_{\xi'\xi} \coloneqq R_{\xi'} R_\xi^{-1}$ is the unique rigid transformation satisfying $g_{\xi'} = T_{\xi'\xi} \circ g_\xi$ on $U_\xi\cap U_{\xi'}$.
    \item Fix any $\xi_0 \in \mathcal{X}$. Every $\xi \in \mathcal{X}$ is joined to $\xi_0$ by a chain $\xi_0, \xi_1, \ldots, \xi_m = \xi$ with $U_{\xi_{i-1}} \cap U_{\xi_i} \neq \emptyset$. For every such chain,
    \begin{equation}
        T_{\xi_0 \xi_1} T_{\xi_1 \xi_2} \cdots T_{\xi_{m-1} \xi_m} \circ g_\xi = R_{\xi_0} \circ \iota^{-1} \quad \text{on } U_\xi.
    \end{equation}
    In particular, $\Theta \coloneqq R_{\xi_0} \circ \iota^{-1}$ depends only on $g_{\xi_0}$ and is a local $\rho$-isometry.
\end{enumerate}
\end{proposition}

\begin{proof}
(a) By Lemma~\ref{lem:flat}, $g_\xi = R_\xi \circ \iota^{-1}$ and $g_{\xi'} = R_{\xi'} \circ \iota^{-1}$. It follows immediately that $g_{\xi'} = T_{\xi'\xi} \circ g_\xi$ on the overlap. By Lemma~\ref{lem:ball}, the overlap is the image under $\iota$ of a nonempty open set. The overlap thus contains points $\iota(y_0), \ldots, \iota(y_d)$ with $y_0, \ldots, y_d$ affinely independent. Observe that their images $g_\xi(\iota(y_i)) = R_\xi y_i$ are also affinely independent. Since a rigid transformation is determined by its values at $d+1$ affinely independent points, this proves uniqueness.

(b) The balls $B(x,\dist(x,\Gamma))$ form an open cover of $\Omega$. Since \(\Omega\) is connected, any two points $x, x' \in \Omega$ are joined by a finite chain of these balls with consecutive overlaps. By Lemma~\ref{lem:ball}, $\iota$ maps these balls onto the canonical pieces, which gives the required chains from $\xi_0$ to every $\xi\in\mathcal{X}$. Along any such chain, the rigid transformations telescope. Together with Lemma~\ref{lem:flat}, this gives
\begin{equation}
    T_{\xi_0 \xi_1} \cdots T_{\xi_{m-1} \xi_m} \circ g_\xi = R_{\xi_0 }R_\xi^{-1} \circ g_\xi = R_{\xi_0} \circ \iota^{-1} \quad \text{on } U_\xi.
\end{equation}
The right-hand side depends on the flat charts only through $R_{\xi_0}$, which is determined by $g_{\xi_0}$. Finally, by Lemma~\ref{lem:ball}, $\iota^{-1}$ preserves $\rho$ on each $U_\xi = B_\rho(\xi, \hat\delta(\xi))$, and hence so does $\Theta$. Thus, $\Theta$ is a local $\rho$-isometry.
\end{proof}

\begin{proposition}
\label{prop:embedding}
For every local $\rho$-isometry $\Theta \colon \mathcal{X} \to \R^d$, there is a unique $R\in E(d)$ with $\Theta(\iota(x)) = Rx$ for all $x \in \Omega$. In particular, $\Theta(\mathcal{X}) = R\Omega$.
\end{proposition}

\begin{proof}
For all $x \in \Omega$, there exists a radius $r \in (0, \dist(x, \Gamma)]$ such that $\Theta$ preserves $\rho$ on $B_\rho(\iota(x),r)$. By Lemma~\ref{lem:ball}, $\Theta \circ \iota$ preserves distances on $B(x,r)$. Since $\Omega$ is connected, Lemma~\ref{lem:glue} shows that there is a unique $R\in E(d)$ such that $\Theta\circ\iota=R|_\Omega$.
\end{proof}

\subsection{Step 5: Domain and Boundary}
\label{ssec:output}
 
\begin{proposition}[Domain and boundary]
\label{prop:boundary}
Let $\Theta$ and $R$ be as in Proposition~\ref{prop:embedding}, and let $F$ be as in Lemma~\ref{lem:signed} with $A=\Omega$. Then $\hat F=F\circ R^{-1}$. Consequently, $\hat\Omega = \{\hat F>0\} = R\Omega$ and $\hat\Gamma = \{\hat F=0\} = R\Gamma$.
\end{proposition}
 
\begin{proof}
By Corollary~\ref{cor:interior} and Proposition~\ref{prop:embedding}, every $\xi\in\mathcal{X}$ has the form $\iota(x)$. Then,
\begin{equation}
    \hat F(y) = \sup_{x\in\Omega} \left(\dist(x, \Gamma) - |y - Rx|\right) = F(R^{-1}y),
\end{equation}
since \(R\) is an isometry. The conclusions follow from Lemma~\ref{lem:signed}.
\end{proof}

\section{Conclusions and Outlook}

In this paper, we show that the nonlinear interactions between the normal modes provide the missing geometric information required to reconstruct the drum. For any local $\phi^n$ interaction with integer $n \geq 3$, we give an explicit reconstruction procedure for bounded Euclidean domains regular in capacity. Its input consists solely of the Dirichlet eigenvalues and the \(n\)-vertex interaction coefficients, given in some real orthonormal eigenbasis of the Laplacian. In other words, in keeping with the spirit of Kac's question, nothing is used beyond what one can hear. The procedure recovers the coupling constant and reconstructs the domain and its boundary up to rigid transformation.

Moreover, we show that the assumption of regularity in capacity is sharp. Every bounded domain has the same spectrum and vertex as its capacity-regular hull, but the two are congruent if and only if the original domain is also regular in capacity.

Along the way, we prove a uniform version of the \textit{principle of not feeling the boundary} for every bounded open set that is regular in capacity, extending the results of van den Berg and Norris \cite{vdB,No} beyond Euclidean domains that satisfy $\Omega=\operatorname{int}\overline\Omega$.

A natural direction for future work is to determine whether the rigidity and reconstruction results also hold for Neumann or Robin boundary conditions. Unlike the Dirichlet case, the Neumann Laplacian on a bounded domain need not have a discrete spectrum, so additional boundary regularity may be required.

Another direction of interest is to ask how much data the reconstruction actually requires. Our procedure currently uses the full spectrum and all vertex coefficients. It would be valuable to understand how accurately a domain can be recovered from finitely many of these data and how stable this recovery is under perturbations. It would also be interesting to determine whether finitely many contracted vertex operators suffice for exact reconstruction.

\section*{Acknowledgements}

S. Chen acknowledges the support of the Natural Sciences and Engineering Research Council of Canada (NSERC) through a Canada Graduate Scholarship [funding reference number CGS D-600997-2025]. We are deeply grateful to Achim Kempf, without whom this work would not exist. We thank him for the many valuable discussions throughout the project and for reading drafts of this paper. We also acknowledge his support through his NSERC Discovery Grant and a grant from the Dieter Schwarz Foundation. Research at Perimeter Institute is supported in part by the Government of Canada through the Department of Innovation, Science and Industry Canada and by the Province of Ontario through the Ministry of Colleges and Universities.

\begin{appendices}
\section{Brownian Motion}
\label{app:distance}

Let $B$ be Brownian motion in $\R^d$ with generator $\Delta$, so that its transition density is $G_t(|x-y|)$. We write $\mathbb{P}_y$ and $\mathbb{E}_y$ for the probability and expectation under which $B$ starts at $y$. For an open set $O\subset\R^d$, let $\tau_O \coloneqq \inf\{t > 0 : B_t \not\in O\}$ be its first exit time from $O$, with $\inf\emptyset \coloneqq \infty$. For a closed set $K \subset \R^d$, let $\tau_{\R^d \setminus K} = \inf\{t > 0 : B_t \in K\}$ be its hitting time. A set $A \subset \R^d$ is called \textbf{polar} if $\operatorname{cap}(A) = 0$ and \textbf{non-polar} if $\operatorname{cap}(A) > 0$.

\begin{lemma}
\label{P:hunt}
Let $O\subset\R^d$ be open, and let $p_t^O$ be the transition density of $B$ killed on leaving $O$. Then $p_t^O$ is continuous on $O\times O$ and coincides with $p_t$ when $O=\Omega$. Moreover, for all $x\in O$ and $t>0$,
\begin{equation}
  G_t(0)-p_t^O(x,x)=\mathbb{E}_x\left[G_{t-\tau_O}(|B_{\tau_O}-x|) ; \, \tau_O<t\right].
\end{equation}
\end{lemma}

Since \cite{CZ} uses Brownian motion \(W\) with generator $\frac{1}{2} \Delta$, we apply the time change $B_t = W_{2t}$. The existence and continuity of the killed heat kernel then follow from \cite[Thm.~2.4]{CZ}. The identity follows from \cite[\S 2.2, (3)--(4)]{CZ}. The identification $p_t^\Omega = p_t$ follows from \cite[Thms.~2.7 and~2.13]{CZ}. Chung and Zhao state these results for domains, but they extend to arbitrary open sets by applying them componentwise.
 
\begin{lemma}
\label{P:hit}
Let $z \in \Gamma$ and $\varepsilon > 0$. Suppose that $K\coloneqq\overline{ B(z,\varepsilon)} \setminus \Omega$ is non-polar. Then, for all \(y \in \Omega\), $s > 0$, and $\theta \in (0,1)$,
\begin{equation}
    \mathbb{P}_y(\tau_{\R^d\setminus K} \leq s) \geq \operatorname{cap}(K) \theta s \, \frac{e^{-s}}{(4\pi s)^{d/2}} \exp\left(-\frac{(|y - z| + \varepsilon)^2}{4(1 - \theta) s}\right).
\end{equation}
\end{lemma}

\begin{proof}
Let $\mu_K$ be the $1$-equilibrium measure of $K$ (see \cite[Section~2.2, p.~82]{FOT}) for the Dirichlet form
\begin{equation}
    f \longmapsto \int_{\R^d} |\nabla f|^2 \, dx,
    \qquad f \in H^1(\R^d).
\end{equation}
This is the Dirichlet form associated with $B$, and its $1$-capacity agrees with $\operatorname{cap}$ as defined in Section~\ref{sec:setting}. By \cite[(2.2.13)]{FOT}, $\mu_K$ is supported on $K$ and satisfies $\mu_K(K) = \operatorname{cap}(K) > 0$. Additionally, by \cite[(4.1.1), Lem.~4.2.4, and Exer.~4.2.2]{FOT}, the function
\begin{equation}
    \Phi_K(x) \coloneqq \int_0^\infty e^{-t} \int_K G_t(|x - w|) \mu_K(dw) \, dt
\end{equation}
is a $1$-excessive version of the $1$-potential $e_K = U_1\mu_K$. By \cite[Thm.~4.2.5 and (4.1.9)]{FOT}, the function \(\Psi_K(x) \coloneqq \mathbb E_x[\exp(-\tau_{\R^d\setminus K})]\), with the convention $e^{-\infty} \coloneqq 0$, is also a $1$-excessive version of the $1$-potential. Thus, \(\Phi_K = \Psi_K\) almost everywhere. Since $B$ has transition density $G_t$, the definition of $1$-excessive functions \cite[\S A.2, p.~393]{FOT} gives
\begin{equation}
    \Phi_K(x) = \lim_{t \downarrow 0} \left(e^{-t} \mathbb E_x[\Phi_K(B_t)]\right) = \lim_{t \downarrow 0} \left(e^{-t} \mathbb E_x[\Psi_K(B_t)]\right) = \Psi_K(x) \quad \text{for all } x \in \R^d.
\end{equation}
Fix any $y\in\Omega$, $s>0$, and $\theta\in(0,1)$. By the Markov property at time $s$, 
\begin{align}
    \Phi_K(y) &= \mathbb E_y[e^{-\tau_{\R^d \setminus K}} ; \, \tau_{\R^d \setminus K} \leq s] + e^{-s} \mathbb E_y[\Phi_K(B_s); \, \tau_{\R^d \setminus K} > s] \nonumber \\
    &\leq \mathbb P_y(\tau_{\R^d \setminus K} \leq s) + e^{-s} \mathbb E_y[\Phi_K(B_s)].
\end{align}
By Tonelli's theorem and the Chapman--Kolmogorov equation, the last term equals
\begin{equation}
    e^{-s} \mathbb E_y[\Phi_K(B_s)] = \int_s^\infty e^{-t} \int_K G_t(|y-w|) \, \mu_K(dw) \, dt.
\end{equation}
Subtracting it from $\Phi_K(y)$ gives
\begin{equation}
    \mathbb P_y(\tau_{\R^d\setminus K} \leq s) \geq \int_0^s e^{-t} \int_K G_t(|y-w|) \, \mu_K(dw) \, dt.
\end{equation}
For every $w \in K$, we have $|y-w| \leq |y-z| + \varepsilon$. Thus, for all $t \in [(1-\theta)s,s]$,
\begin{equation}
    e^{-t} G_t(|y-w|) \geq \frac{e^{-s}}{(4\pi s)^{d/2}} \exp\left(-\frac{(|y-z|+\varepsilon)^2}{4(1-\theta)s}\right).
\end{equation}
Restricting the time integral to \([(1-\theta)s,s]\) and using $\mu_K(K) = \operatorname{cap}(K)$, we obtain the desired result.
\end{proof}

\begin{proof}[Proof of Theorem~\ref{prop:distance}]
For all \(x \in \Omega\), define $\delta(x) \coloneqq \dist(x, \Gamma)$. Note that $\delta(x) \leq \operatorname{diam}(\Omega)$. We first show that $D_t(x) > 0$, so the logarithm is defined. By the Chapman--Kolmogorov equation and \eqref{eq:domination},
\begin{equation}
    p_t(x, x) = \int_\Omega p_{t/2}(x, y)^2 \, dy \leq \int_\Omega G_{t/2}(|x-y|)^2 \, dy < \int_{\R^d} G_{t/2}(|x-y|)^2 \, dy = (4 \pi t)^{-d/2},
\end{equation}
where the inequality is strict because $\Omega$ is bounded. Hence, $D_t(x) > 0$ for every $x \in \Omega$ and $t > 0$. This argument uses only the boundedness of $\Omega$.

To prove the remainder of the theorem, it suffices to show that, uniformly in $x \in \Omega$,
\begin{equation}
    -t \log D_t(x) \geq \delta(x)^2 - o(1), \qquad -t \log D_t(x) \leq \delta(x)^2 + o(1).
\end{equation}

For the lower bound, observe that \eqref{eq:vdB} with $y=x$ gives $D_t(x)\leq P_d(\delta(x)^2/t) \, e^{-\delta(x)^2/t}$. Since $P_d$ is nondecreasing on $[0,\infty)$,
\begin{equation}
    -t\log D_t(x) \geq \delta(x)^2 - t \log P_d\left((\operatorname{diam}(\Omega))^2/t\right) \quad \text{for all } x \in \Omega.
\end{equation}
The bound follows since the last term tends to zero as $t\to0$.

For the upper bound, fix any $\varepsilon > 0$ and $\theta \in (0,1)$. Since $\Gamma$ is compact, it is covered by finitely many balls $B(z_i, \varepsilon/2)$ with $z_i \in \Gamma$. Observe that every set $\overline{B(z,\varepsilon)} \setminus \Omega$ with $z \in \Gamma$ must contain one of the sets $B(z_i, \varepsilon/2) \setminus \Omega$. These sets have positive capacity because \(\Omega\) is regular in capacity. Hence, 
\begin{equation}
    c_\varepsilon \coloneqq e^{-1} \inf_{z \in \Gamma} \left(\operatorname{cap} \left(\overline{B(z, \varepsilon)} \setminus \Omega\right)\right) > 0.
\end{equation}
Now, for any $x \in \Omega$, choose $z \in \Gamma$ such that $|x - z| = \delta(x)$. Define the compact set $K \coloneqq \overline{B(z, \varepsilon)} \setminus \Omega$. From the previous argument, it is non-polar. The open set $O \coloneqq \R^d \setminus K$ contains $\Omega$, and its exit time is $\tau_O$. By domain monotonicity and Lemma~\ref{P:hunt},
\begin{equation}
\label{eq:expectation}
    G_t(0) - p_t(x, x) \geq G_t(0) - p_t^O(x, x) \geq \mathbb{E}_x [G_{t-\tau_O}(|B_{\tau_O}-x|) ; \, \tau_O \leq t/2].
\end{equation}
On the event $\{\tau_O\leq t/2\}$, we have $t-\tau_O\in[t/2,t)$. Moreover, continuity of the path and closedness of $K$ give $B_{\tau_O} \in K$. Then $|B_{\tau_O} - x| \leq |x-z| + \varepsilon = \delta(x)+\varepsilon$. Substituting these bounds into the free heat kernel gives
\begin{equation}
    G_{t-\tau_O}(|B_{\tau_O} - x|) \geq G_t(0) \exp\left(-\frac{(\delta(x) + \varepsilon)^2}{2t}\right).
\end{equation}
Inserting this expression into the expectation of \eqref{eq:expectation} gives
\begin{equation}
    G_t(0) - p_t(x,x) \geq G_t(0) \exp\left(-\frac{(\delta(x) + \varepsilon)^2}{2t}\right) \mathbb P_x(\tau_O \leq t/2).
\end{equation}
Dividing by $G_t(0)$ and applying Lemma~\ref{P:hit} with $s=t/2$, we obtain, for $0<t\leq2$,
\begin{equation}
    D_t(x) \geq c_\varepsilon (2\pi t)^{-d/2} \theta \frac{t}{2} \exp\left(-\frac{(\delta(x) + \varepsilon)^2}{(1 - \theta) t}\right).
\end{equation}
Since $\delta(x) \leq\operatorname{diam}(\Omega)$, we have
\begin{equation}
    \limsup_{t \to 0} \sup_{x \in \Omega} \left(-t \log D_t(x) - \delta(x)^2 \right) \leq \frac{\theta (\operatorname{diam}(\Omega))^2 + 2 \varepsilon \operatorname{diam}(\Omega) + \varepsilon^2}{1 - \theta}.
\end{equation}
Letting $\theta \to 0$ and then $\varepsilon \to 0$ gives the upper bound, proving the claim.
\end{proof}

\section{Euclidean Geometry}
\label{sssec:rigidity}

Steps~4 and~5 use three elementary facts of Euclidean geometry. We prove them for completeness.
 
\begin{lemma}[Trilateration]
\label{lem:trilateration}
Let $A \subset \R^d$ contain $d+1$ affinely independent points. If $f \colon A \to \R^d$ preserves distances, then $f = R|_A$ for a unique rigid transformation $R \in E(d)$.
\end{lemma}
 
\begin{proof}
Choose \(d+1\) affinely independent points $a_0,\ldots,a_d\in A$, and define $v_i \coloneqq a_i - a_0$ and $w_i \coloneqq f(a_i) - f(a_0)$ for $i = 1,\ldots,d$. By polarization, and because \(f\) preserves distances, $\langle v_i,v_j\rangle = \langle w_i,w_j\rangle$. Since $v_1,\ldots,v_d$ is a basis, the linear map $L \colon v_i \mapsto w_i$ is orthogonal. Thus, $R(x) \coloneqq f(a_0)+L(x-a_0)$ is a rigid transformation with $Ra_i=f(a_i)$ for $i=0,\ldots,d$. For any $z\in A$, both $Rz$ and $f(z)$ are a distance $|z-a_i|$ away from each $f(a_i)$. Since a point in $\R^d$ is determined by its distances to them, $Rz=f(z)$. Moreover, $R$ is unique because it is an affine map determined by its values at $d+1$ affinely independent points.
\end{proof}
 
\begin{lemma}[Local distance preservation]
\label{lem:glue}
Let $A \subset \R^d$ be nonempty, open, and connected. Let $f \colon A \to \R^d$ be locally distance-preserving, that is, for every $x \in A$, there exists an open ball $B_x \subset A$ containing $x$ on which $f$ preserves distances. Then $f=R|_A$ for a unique rigid transformation $R\in E(d)$.
\end{lemma}
 
\begin{proof}
Every nonempty open subset of $\R^d$ contains $d+1$ affinely independent points. Hence, by Lemma~\ref{lem:trilateration}, for every $x\in A$ there exists a unique rigid transformation $R_x \in E(d)$ such that $f = R_x$ on $B_x$. If $B_x \cap B_y \neq \emptyset$, then $R_x = R_y$. Thus, the map $x\mapsto R_x$ is locally constant. Since $A$ is connected, it is constant. Hence, $f=R|_A$ for a unique rigid transformation $R\in E(d)$.
\end{proof}

\begin{lemma}[Signed distance]
\label{lem:signed}
Let $A \subset \R^d$ be nonempty, open, and bounded. For any \(y \in \R^d\), define \(F(y) \coloneqq \sup_{x \in A}(\dist(x, \partial A) - |y - x|)\). Then $F = \dist(\cdot, \partial A)$ on $A$, and $F = -\dist(\cdot, A)$ on \(\R^d \setminus A\). In particular, \(A = \{F > 0\}\) and \(\partial A = \{F = 0\}\).
\end{lemma}
 
\begin{proof}
Let $y\in A$. Taking $x=y$ gives $F(y)\geq\dist(y,\partial A)$. Since $\dist(\cdot,\partial A)$ is Lipschitz with Lipschitz constant $1$, we have $\dist(x,\partial A)-|y-x|\leq\dist(y,\partial A)$ for every $x\in A$. Hence, $F(y)=\dist(y,\partial A)$. Now, let $y\notin A$ and $x\in A$. The segment $[x,y]$ must intersect $\partial A$ at some point $z$, so
\begin{equation}
    \dist(x,\partial A)-|y-x|\leq|x-z|-|x-z|-|z-y|=-|z-y|\leq-\dist(y,A).
\end{equation}
Taking the supremum over $x$ gives $F(y)\leq-\dist(y,A)$. Conversely, $\dist(x,\partial A)\geq0$ gives $F(y)\geq\sup_{x\in A}(-|y-x|)=-\dist(y,A)$.
\end{proof}

\end{appendices}

\bibliographystyle{unsrt}
\bibliography{bib}

\end{document}